\documentclass{article}

\usepackage{tikz}
\usepackage{amsmath}

\usepackage{filecontents}
\usepackage{tablefootnote}

\usepackage{microtype}
\usepackage{algorithm}
\usepackage[spaceRequire=false]{algpseudocodex}
\usepackage[utf8]{inputenc} 
\usepackage{listings}
\usepackage{xspace}
\usepackage{fvextra}
\usepackage{subcaption}
\usepackage{soul}
\usepackage{enumitem}
\usepackage{booktabs}
\usepackage{multirow}
\usepackage{tcolorbox}
\usepackage[subtle]{savetrees}
\usepackage{makecell}
\usepackage{colortbl}
\usepackage{hyperref}

\usepackage[capitalize,nameinlink]{cleveref}
\crefname{figure}{Fig.}{Figs.}
\crefname{listing}{Listing}{Listings}
\crefname{section}{\S}{Sections}
\crefname{table}{Tab.}{Tables}
\crefname{algorithm}{Algorithm}{Algorithms}
\crefname{line}{Line}{Lines}
\crefname{equation}{Eq.}{Eqs.}
\crefname{appendix}{Appendix}{Appendices}

\newcounter{rq}
\renewcommand{\therq}{\arabic{rq}}

\crefname{rq}{RQ}{RQs}
\Crefname{rq}{RQ}{RQs}
\crefformat{rq}{#2RQ#1#3}
\Crefformat{rq}{#2RQ#1#3}

\newenvironment{rqlist}{%
  \begin{list}{}{%
    \setlength{\leftmargin}{3.5em}%
    \setlength{\labelwidth}{3.0em}%
    \setlength{\labelsep}{0.5em}%
    \setlength{\itemsep}{1pt}%
    \setlength{\topsep}{2pt}%
    \setlength{\parsep}{0pt}%
    \setlength{\partopsep}{0pt}%
  }%
}{%
  \end{list}%
}

\newcommand{\rqitem}[2]{%
  \refstepcounter{rq}%
  \label{#1}%
  \item[\textbf{RQ\therq.}]%
  #2%
}

\newcommand{\myparagraph}[1]{\smallskip\noindent\textbf{#1.}}

\newcommand{\benchmark}{\textsc{Alert-Bench}\xspace}

\newif\ifshowcomment
\showcommenttrue

\ifshowcomment
    \newcommand{\pgao}[1] {{\footnotesize\color{red}[Peng: #1]}}
    \newcommand{\saimon}[1] {{\footnotesize\color{orange}[Saimon: #1]}}
\else
    \newcommand{\pgao}[1]{}
    \newcommand{\saimon}[1]{}
\fi

\newcommand{\eat}[1]{}

\definecolor{thesisblue}{RGB}{25,90,170}
\definecolor{adversaryred}{RGB}{190,60,30}       
\definecolor{judgegreen}{RGB}{30,130,60}
\definecolor{dpgray}{RGB}{90,90,110}

\definecolor{studybg}{HTML}{FCEDEC}
\definecolor{studyfg}{HTML}{9B3A32}
\definecolor{aidabg}{HTML}{EAF5EC}
\definecolor{aidafg}{HTML}{2F6B3B}
\definecolor{headergray}{HTML}{F3F4F6}

\newtcolorbox{findingbox}{colback=black!6, colframe=black!6, boxrule=0pt, arc=1.5pt,
  left=5pt, right=5pt, top=3pt, bottom=3pt, before skip=6pt, after skip=6pt}

\definecolor{mkdirectprompt}{HTML}{3F4652}
\definecolor{mkreact}{HTML}{C0392B}
\definecolor{mkselfconsistency}{HTML}{D68A1C}
\definecolor{mkselfrefine}{HTML}{8E63C4}
\definecolor{mkcove}{HTML}{1F9E74}
\definecolor{worstcell}{HTML}{ECEDEF}
\newcommand{\mkdirectprompt}{\tikz[baseline=-0.6ex]{\fill[mkdirectprompt] (0,0) circle (1.7pt);}}
\newcommand{\mkreact}{\tikz[baseline=-0.6ex]{\fill[mkreact] (-1.5pt,-1.5pt) rectangle (1.5pt,1.5pt);}}
\newcommand{\mkselfconsistency}{\tikz[baseline=-0.6ex]{\fill[mkselfconsistency] (0,2pt) -- (1.7pt,0) -- (0,-2pt) -- (-1.7pt,0) -- cycle;}}
\newcommand{\mkselfrefine}{\tikz[baseline=-0.6ex]{\fill[mkselfrefine] (0,1.9pt) -- (1.8pt,-1.25pt) -- (-1.8pt,-1.25pt) -- cycle;}}
\newcommand{\mkcove}{\tikz[baseline=-0.6ex]{\fill[mkcove] (0,-1.9pt) -- (1.8pt,1.25pt) -- (-1.8pt,1.25pt) -- cycle;}}

\usepackage[T1]{fontenc}
\usepackage{xcolor}
\usepackage{fvextra}
\usepackage{tcolorbox}
\usepackage[scaled=1.00]{inconsolata}

\tcbuselibrary{breakable,skins}

\definecolor{thesisblue}{RGB}{25,90,170}
\definecolor{adversaryred}{RGB}{190,60,30}
\definecolor{judgegreen}{RGB}{30,130,60}
\definecolor{dpgray}{RGB}{90,90,110}

\DefineVerbatimEnvironment{prompttext}{Verbatim}{
  fontsize=\small,
  formatcom=\ttfamily,
  baselinestretch=1.15,
  breaklines=true,
  breakanywhere=false,
  breakindent=0pt,
  breakautoindent=false,
  breaksymbolleft={},
  breaksymbolright={},
  xleftmargin=0pt,
  xrightmargin=0pt
}

\tcbset{
  agentprompt/.style={
    enhanced jigsaw,
    breakable,
    coltitle=white,
    fonttitle=\bfseries\small,
    boxrule=0.6pt,
    arc=2pt,
    left=6pt,
    right=6pt,
    top=7pt,
    bottom=7pt,
    toptitle=2pt,
    bottomtitle=2pt,
    before skip=10pt,
    after skip=10pt,
    attach boxed title to top left={
      yshift=-2mm,
      xshift=4mm
    }
  }
}

\newtcolorbox{strategistpromptbox}[1][]{%
  agentprompt,
  colback=thesisblue!7!white,
  colframe=thesisblue,
  title={#1},
  boxed title style={
    colback=thesisblue,
    colframe=thesisblue,
    arc=1.5pt,
    boxrule=0pt,
    left=5pt,
    right=5pt
  }
}

\newtcolorbox{adversarypromptbox}[1][]{%
  agentprompt,
  colback=adversaryred!7!white,
  colframe=adversaryred,
  title={#1},
  boxed title style={
    colback=adversaryred,
    colframe=adversaryred,
    arc=1.5pt,
    boxrule=0pt,
    left=5pt,
    right=5pt
  }
}

\newtcolorbox{judgepromptbox}[1][]{%
  agentprompt,
  colback=judgegreen!7!white,
  colframe=judgegreen,
  title={#1},
  boxed title style={
    colback=judgegreen,
    colframe=judgegreen,
    arc=1.5pt,
    boxrule=0pt,
    left=5pt,
    right=5pt
  }
}

\usepackage[dblblindworkshop, final]{neurips_2026}

\usepackage[utf8]{inputenc} 
\usepackage[T1]{fontenc}    
\usepackage{hyperref}       
\usepackage{url}            
\usepackage{booktabs}       
\usepackage{amsfonts}       
\usepackage{nicefrac}       
\usepackage{microtype}      
\usepackage{xcolor}         

\title{Benchmarking LLM Agents for SOC Alert Triage: Performance and Failure Modes}

\workshoptitle{The Third Workshop on Agents in the Wild: Safety, Security, and Beyond}

\author{%
  Saimon Amanuel Tsegai \\
  Department of Computer Science\\
  Virginia Tech\\
  \texttt{saimon.tsegai@vt.edu} \\
  \And
  Peng Gao \\
  Department of Computer Science \\
  Virginia Tech \\
  \texttt{penggao@vt.edu} \\
}

\begin{document}

\maketitle

\begin{abstract}
    Tool-using large language model (LLM) agents are being explored for security operations, yet how different reasoning strategies perform and fail in end-to-end security operations center (SOC) alert triage remains unclear. A detector alert rarely contains enough context to resolve a case. The agent must retrieve surrounding telemetry and judge when it has enough information to dismiss the alert or escalate it to an analyst. An evaluation must therefore begin with the alert and examine both what the agent retrieves and when it ends the investigation.
We introduce \benchmark, an interactive benchmark in which each investigation begins with one detector-generated alert and no predefined investigation question or preselected telemetry records. The agent searches surrounding telemetry through a fixed tool interface and returns a dismiss-or-escalate decision when it considers the investigation complete. The benchmark records the investigation trajectory. With the alerts, task instructions, tools, and telemetry access held fixed, we compare five tool-using configurations with three models on two multi-stage attack scenarios, in 24{,}960 investigations over 1{,}664 alerts.
No configuration is best across models and scenarios, and a configuration that revises its initial decision is last in five of the six model--scenario pairs. Greater computational effort does not correspond to better triage. Attack-related alerts are dismissed more often as queries return more empty results. When revision changes a decision, it usually overturns a correct one. Yet only one of 325 attacks is missed by every configuration and model, showing that failures differ across reasoning strategies. These findings indicate that alert-triage evaluation should examine investigation trajectories alongside final decisions.

\end{abstract}


\section{Introduction}
\label{sec:introduction}

Recent security research applies large language model (LLM) systems to penetration testing, threat intelligence, incident analysis, and alert triage~\citep{pentestgpt,ctinexus,siabench,cortex}. End-to-end security operations center (SOC) alert triage tests whether a tool-using agent can investigate from an incomplete starting point. Each case begins when a detector matches observed activity to a rule. The resulting alert records this match, but resolving the case often depends on surrounding telemetry~\citep{socalerts,true_attacks_benign}. During the investigation, the agent chooses what telemetry to retrieve and judges when the retrieved information is sufficient for a decision. Dismissal ends the alert's triage path, whereas escalation sends it to an analyst for further investigation. An incorrect dismissal may leave an attack uninvestigated, while escalating benign activity consumes analyst attention~\citep{layman:falsepositive,tariq:fatigue}. We study how representative reasoning strategies perform across this process and where their investigations fail.

Studying this process calls for an evaluation that begins before relevant context has been selected. Artifact-centered tasks begin after information acquisition and measure how an agent interprets preselected supporting inputs~\citep{siabench}. Question-centered investigations instead organize the search around a predefined investigation question. Alert triage begins without these supporting inputs or such a question. A final decision alone does not reveal whether the agent searched relevant telemetry or stopped after an uninformative query. An end-to-end alert-triage benchmark should therefore evaluate the investigation alongside its outcome.

We introduce \benchmark to implement this evaluation over replayed enterprise telemetry~\citep{aitldsv2,aitads}. Each investigation begins with one detector-generated alert, without a predefined question or preselected supporting records. A fixed Security Information and Event Management (SIEM) interface gives every configuration the same access to surrounding host and network activity. Surrounding records enter the investigation only through the agent's queries. \benchmark records the queries, returned information, execution errors, revisions, and final decision in their original order. This investigation trajectory makes information acquisition part of the measured task. It also distinguishes a query that fails to execute from one that executes successfully and returns no records. The study can therefore examine retrieval and decision revision. It can also relate the final decision to the information available when the agent stops.

We use \benchmark to compare Direct-Prompt, ReAct, Self-Consistency, Self-Refine, and CoVe. These configurations cover one-pass tool use, sequential reasoning and action, independent sampling, same-context review, and explicit verification. Each configuration runs with GPT-4.1 and GPT-5.4 from OpenAI and with Claude Haiku 5.5 from Anthropic, on two scenarios that differ in network and attack prevalence. All configurations and models share the same alerts, task instructions, SIEM operations, and replayed telemetry. Each configuration investigates every alert once with every model, producing 24{,}960 investigations on 1{,}664 alerts. Their control flow and computational budgets remain part of each complete configuration. The matched design supports alert-level comparisons among the configurations; it does not isolate the causal effect of one strategy component.

No configuration is best across models and scenarios. For GPT-4.1, Direct-Prompt has the highest F1 score on one scenario, 0.744, and the lowest on the other, 0.400. Self-Refine or CoVe is last in five of the six model--scenario pairs, and greater computational effort does not correspond to better triage. The trajectories show that attack-related alerts are dismissed more often as queries return more empty results. When revision changes a decision, it usually overturns a correct one, and CoVe's revision lowers F1 in every model--scenario pair. Only one of 325 attacks is missed by every configuration and model, showing that failures differ across reasoning strategies. These behaviors recur across models and scenarios, while the configuration ranking does not.

\myparagraph{Contributions}
This paper makes three contributions.

\begin{enumerate}[
  align=left,
  label=\textbf{\arabic*.},
  labelsep=0.5em,
  leftmargin=*,
  itemsep=0.45\baselineskip,
  topsep=0.35\baselineskip,
  parsep=0pt
]

  \item \textbf{Controlled empirical study.}
  We compare five tool-using agent configurations with three models on 1{,}664 alerts from two scenarios under matched alert, tool, telemetry, and task conditions, producing 24{,}960 investigations. The study characterizes triage performance, computational effort, investigation behaviors associated with failure, and error overlap, and it tests which results hold across models and scenarios.

  \item \textbf{Interactive SOC alert-triage benchmark.}
  We introduce \benchmark for investigations that begin with a detector-generated alert and no predefined question or preselected telemetry records. The agent chooses what to retrieve and judges when the retrieved information is sufficient for dismissal or escalation. Its recorded trajectories support the controlled study of end-to-end alert investigation and triage.

  \item \textbf{Investigation-trajectory failure analysis.}
  We connect final decisions to retrieval outcomes and decision revision. Missed attacks accompany empty results, and revision usually overturns correct decisions. Error-overlap measurements further show that many failures differ across configurations and models.

\end{enumerate}


\section{Related Work}
\label{sec:related_work}

\myparagraph{Automated SOC alert triage}
Prior SOC automation reduces the events that analysts must inspect through event modeling and alert correlation. Other methods reconstruct causal activity for the same purpose. DeepLog and DISTDET learn event patterns for anomaly detection~\citep{deeplog,distdet}. DeepCASE groups related security events for operator review, while HOLMES correlates suspicious information flows with attack stages~\citep{deepcase,holmes}. NoDoze and RapSheet analyze dependency graphs for suspicious activity~\citep{nodoze,rapsheet}. FLASH also uses provenance graphs for detection~\citep{flash}. These systems construct investigation context through fixed pipelines or learned representations.

\myparagraph{LLM-based security investigation}
Prior work studies LLMs for incident response and analyst assistance~\citep{llms_in_incident_response,llms_in_the_soc_study}. AuditLLM studies log-based threat detection~\citep{auditllm}. CORTEX instantiates a task-specific multi-agent architecture for alert triage. Its specialized agents analyze behavior and acquire evidence for calibrated workflows. They coordinate a final assessment over production-derived investigation traces~\citep{cortex}.

\myparagraph{Security-investigation benchmarks}
Security-investigation benchmarks define tasks at different points in the investigative process. SIABench covers 25 incident-analysis scenarios and 135 alert-triage scenarios. Its tasks provide an explicit investigation question together with a scenario and selected artifacts and tools~\citep{siabench}. AuditBench evaluates five LLMs on four tasks over targeted Linux and Windows audit logs, including detector-alert triage. It studies how the model and prompt affect results under different log representations~\citep{auditbench}. ExCyTIn-Bench gives agents interactive database access to telemetry from eight Azure attack chains. Its 589 tasks ask security questions generated from investigation-graph paths that also define intermediate progress signals~\citep{excytin}. SIR-Bench studies cloud incident response from initial alert details. It scores triage accuracy and novel finding discovery over evidence retrieved from controlled AWS environments. Its evaluation also covers tool-use appropriateness~\citep{sirbench}. Its 794 cases come from 129 anonymized incident patterns, and an LLM judge scores the findings of its authors' agent. \benchmark instead replays a public attack dataset through a SIEM and scores each decision against the dataset's event-level labels. It also compares several models and reasoning strategies under one interface. These benchmarks differ in their starting information and whether the investigation objective is specified in advance. They also expose different parts of retrieval behavior for scoring.

\myparagraph{Inference-time reasoning strategies}
The four published strategies in our study were proposed and evaluated outside security. ReAct interleaves reasoning with tool actions on knowledge-intensive and interactive decision-making tasks~\citep{react}. Self-Consistency samples several reasoning paths and selects the most consistent answer~\citep{selfconsistency}. Self-Refine revises an output through self-feedback, and CoVe checks a draft answer through planned verification questions~\citep{selfrefine,cove}. Other work finds that LLMs struggle to locate errors in reasoning traces and that self-correction without external feedback can lower accuracy~\citep{llms_cant_reason_errors,llms_cant_selfcorrect}. \benchmark evaluates these strategies on alert triage, where each decision depends on telemetry that the agent chooses to retrieve.


\section{\benchmark}
\label{sec:benchmark}

\subsection{Benchmark Task}
\label{subsec:bench_task}

Our study requires a benchmark aligned with the starting point of SOC alert triage. Each alert investigation begins with one detector-generated alert as its sole case-specific input. The agent receives no predefined investigation question or preselected telemetry records. The agent chooses what to query and judges when the available information is sufficient for dismissal or escalation. The attack-related or benign label remains hidden from the agent and is used only for scoring.

The task is partially observable at the start because the alert reports a detection-rule match but may omit surrounding activity needed to resolve it. Information acquisition is interactive because each query can depend on the alert and earlier results. \benchmark records the queries, results, execution errors, and decisions in their original order. These records form the investigation trajectory used to compare final decisions and investigation behavior under matched task conditions.

\begin{figure}[t]
\centering
\includegraphics[width=0.8\columnwidth]{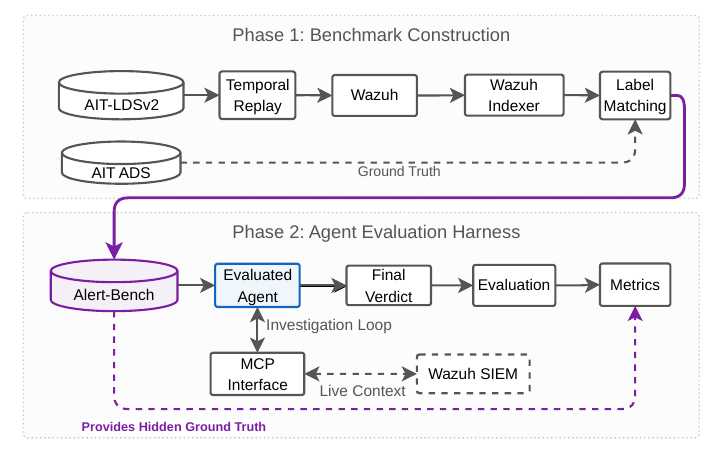}
\caption{Construction and evaluation in \benchmark. AIT-LDSv2 telemetry is replayed through Wazuh, and the resulting detector alerts are aligned with AIT-ADS ground truth. During evaluation, an agent receives one alert, queries the replayed telemetry through a fixed interface, and returns a dismiss-or-escalate decision. The ground-truth label remains outside the interface and is used only for scoring.}
\label{fig:alertbench_pipeline}
\end{figure}

\subsection{Environment and Ground Truth}
\label{subsec:bench_construction}

\myparagraph{Source data}
\benchmark builds the alert-triage task from AIT-LDSv2 and AIT-ADS. AIT-LDSv2 provides recorded enterprise telemetry and event-level attack annotations from multi-stage attack scenarios~\citep{aitldsv2}. AIT-ADS provides a procedure for aligning detector alerts with those annotations~\citep{aitads}. Together, the datasets supply the telemetry and ground truth needed to construct alert investigations.

\myparagraph{Replay environment}
We replay the AIT-LDSv2 logs in timestamp order into a Wazuh deployment~\citep{wazuh}. The source data include Suricata alerts, which are ingested with the host telemetry~\citep{suricata}. Wazuh processes the incoming logs through its rule engine and indexes the resulting detector alerts. We preserve the original timestamps and host identities so that activity remains searchable across hosts and time during an investigation.

\myparagraph{Ground-truth labels}
After replay, we apply the AIT-ADS event-based labeling procedure to the detector alerts~\citep{aitads}. Host-log alerts are matched to their labeled source records. Aggregated audit messages are split into their constituent records before matching. Suricata alerts are matched to labeled network flows using their protocol, endpoints, ports, and timestamps. An alert matched to an attack annotation is labeled attack-related. An unmatched alert is labeled benign under the AIT-ADS convention. When one event has several attack labels, a fixed priority order assigns one attack phase for phase-level analysis.

We retain alerts produced from the replayed telemetry and remove alerts caused by unrelated activity on the SIEM host. This filtering uses the alert source and host. It does not use the ground-truth class. The labels are stored outside the investigation interface and remain unavailable to the agent.

\subsection{Agent Interface and Investigation Trajectories}
\label{subsec:bench_harness}

\myparagraph{Investigation interface}
The agent receives the complete detector-alert record and uses an interface built on the Model Context Protocol (MCP)~\citep{mcp}. The alert timestamp anchors all retrieval windows. The interface exposes four SIEM operations.

\begin{itemize}[align=left,labelsep=4pt,leftmargin=*,itemsep=1pt,topsep=2pt]
  \item \texttt{get\_wazuh\_alerts} retrieves alerts by rule identifier and host within a time window.
  \item \texttt{search\_security\_events} retrieves security records for an entity such as an IP address or user name.
  \item \texttt{get\_wazuh\_alert\_summary} aggregates alert counts over a selected field and time window.
  \item \texttt{analyze\_alert\_patterns} identifies spikes and rare entity combinations within a selected time window.
\end{itemize}

A separate host-inventory operation maps SIEM agent identifiers to their hosts. Retrieval operations return matching records, while summary and pattern operations return aggregate information over matching records. All configurations receive the same operation descriptions and parameter definitions. They also receive access to the same replayed telemetry. No operation exposes the ground-truth labels.

\myparagraph{Recorded outcomes}
The interface distinguishes three outcomes for every query. A non-empty result contains at least one matching record. An empty result is a successful query that finds no matching records. An execution error means that the query failed to run. An empty result therefore describes only the selected query; it does not establish that relevant telemetry is absent.

\myparagraph{Investigation trajectories}
The harness stores each investigation as an ordered transcript. It records every operation and its arguments, all returned information, execution errors, intermediate decisions, and the final dismiss-or-escalate decision with its justification. Tool-call counts are stored separately. These records support the retrieval and revision analyses in Section~\ref{subsec:failure_analysis}.

\subsection{Evaluation Corpus}
\label{subsec:bench_corpus}

\myparagraph{Scenario selection}
The construction pipeline applies to all eight AIT-LDSv2 scenarios, which differ in campaign activity and background traffic~\citep{aitldsv2,aitads}. The comparative study uses \textit{russellmitchell} and \textit{wardbeck}. The detector output of \textit{russellmitchell} is benign-dominated and has the smallest published alert volume among the eight AIT-ADS scenarios, making repeated evaluation of several agent configurations tractable. We selected the scenario using these source-data properties before examining results from the evaluated configurations. The \textit{wardbeck} scenario adds a second network with a lower attack prevalence, the share of alerts that are attack-related. Its prevalence of 5.9\% is about one third of \textit{russellmitchell}'s.

The \textit{russellmitchell} replay spans four days. It contains a multi-stage campaign with directory enumeration and WordPress vulnerability scanning, as well as service-scanning and privilege-escalation activity. The two scenarios record separate attack campaigns, with different hosts and background activity. Their samples contain 325 attack-related alerts from four attack phases, raised by host-log and network detection rules. The share of each phase follows the source data.

\myparagraph{Sampling and composition}
The \textit{russellmitchell} evaluation uses a fixed sample of 1{,}247 alerts. Stratified sampling preserves the source class distribution and retains every attack phase present in the campaign. We stratify attack-related alerts by attack phase and benign alerts by detection rule. A fixed sample manifest makes selection deterministic, and every evaluated configuration receives the same alerts. Appendix~\ref{app:corpus_details} gives further sampling details.

The sample contains 225 attack-related and 1{,}022 benign alerts. Among the attack-related alerts, 126 correspond to directory enumeration, 94 to WordPress vulnerability scanning, 3 to service scanning, and 2 to privilege escalation through sudo. Most attack-related alerts come from two web-server rules triggered by HTTP 400 responses during reconnaissance. Successful logins to the Dovecot mail server and generic intrusion-detection events form the largest benign groups. Suricata alerts form another large group.

The \textit{wardbeck} sample contains 417 alerts. A stratified sample of 337 alerts preserves the scenario's prevalence with 20 attack-related and 317 benign alerts. With 20 attacks, one missed attack moves recall by five percentage points, so we add 80 attack-related alerts from the same attack strata. Each alert is investigated separately against the full replayed telemetry, and the added attacks therefore change only how results are aggregated. F1 on \textit{wardbeck} is computed over all 417 alerts.


\section{Study Design}
\label{sec:systematic_study}
\label{subsec:study_design}

We use \benchmark to compare five tool-using agent configurations under matched task conditions with three models on two scenarios. The study measures their final decisions and computational effort. It also examines their investigation trajectories through four research questions.

\begin{rqlist}
\rqitem{rq:study-reliability}{
  How reliably do the evaluated configurations perform interactive SOC alert triage, and does their ranking hold across models and scenarios?
}

\rqitem{rq:study-computation}{
  How does computational effort relate to triage quality across the evaluated configurations?
}

\rqitem{rq:study-behavior}{
  What recurring behaviors in investigation trajectories accompany triage failures?
}

\rqitem{rq:study-overlap}{
  How much do missed attacks overlap across configurations and models, and can shared misses be explained by locally indistinguishable alert content?
}
\end{rqlist}

\myparagraph{Evaluated configurations}
The comparison varies the reasoning strategy used in each evaluated configuration. A reasoning strategy determines how the LLM conducts an investigation and whether it samples alternative investigations or revises a decision. We combine a direct tool-use control with four published inference-time strategies. Together, they span sequential reasoning and action, independent sampling, same-context revision, and explicit verification. Each strategy can operate over the same alert input and SIEM interface without task-specific training or a separate source of telemetry.

Figure~\ref{fig:configurations} in Appendix~\ref{app:strategy_details} defines the complete study set. Direct-Prompt tests a single tool-assisted investigation without a separate revision stage. ReAct~\citep{react} lets each returned result inform the next reasoning step and tool call. Self-Consistency~\citep{selfconsistency} samples three independent ReAct investigations and returns their majority decision. Self-Refine~\citep{selfrefine} reviews an initial investigation in the same reasoning context, while CoVe~\citep{cove} generates verification questions before revising the initial decision. Self-Refine may make two more tool calls after its self-feedback. CoVe answers each of its three to five verification questions in a separate context with tool access, and a final step confirms or revises the decision.

\myparagraph{Matched comparison}
All five configurations receive the same alerts, tool interface, operation descriptions, and replayed telemetry. We run each configuration once on every alert with GPT-4.1 and GPT-5.4 from OpenAI and with Claude Haiku 5.5 from Anthropic. We call one configuration with one model on one scenario a run. The resulting 30 runs contain 24{,}960 investigations over 1{,}664 alerts. The matched design supports comparisons at both the aggregate and alert levels.

We compare each configuration as a complete tool-using setup. Its control flow and computational budget are part of the reasoning strategy because they determine how it investigates and revises decisions. The study therefore supports configuration-level comparisons and associations observed in their trajectories. It does not isolate the causal effect of any one strategy component.

\myparagraph{Measures}
We treat attack-related alerts as the positive class. Precision is the fraction of escalated alerts that are attack-related. Recall is the fraction of attack-related alerts that are escalated. We report the harmonic mean of precision and recall as the F1 score.

Token count measures computational effort separately from triage quality. The trajectory analysis counts empty results and changes between initial and final decisions. An empty result is a successful query with no matching record, as defined in Section~\ref{subsec:bench_harness}; it is distinct from an execution error.

\myparagraph{Statistical procedure}
Comparisons are paired at the alert level because every configuration investigates the same alerts. We use McNemar's exact test for differences in per-alert correctness. We use Spearman's rank correlation for ordered retrieval counts and for the relation between token use and F1.

\myparagraph{Configuration choices}
Direct-Prompt may issue three tool calls, ReAct five, Self-Refine seven, and CoVe ten. Self-Consistency runs three ReAct investigations with five calls each. Observed averages stay below the corresponding cap in every run. GPT-4.1 decodes at a temperature of 0.2 except for Self-Consistency, which uses 0.7 to produce diversity across its sampled investigations. The other two models run at their default temperature without extended reasoning (Appendix~\ref{app:strategy_details}). Appendix~\ref{app:agent_prompts} gives the prompt templates and runtime decision instructions.

\myparagraph{Empirical scope}
The study covers inference-time reasoning strategies that operate through a shared investigation interface without task-specific training. This scope keeps the alert input, available telemetry, task instructions, and tool semantics fixed while varying how an investigation and any revision are organized. Our conclusions apply to these five configurations with the evaluated models and scenarios in the \benchmark task setting.

\section{Results}
\label{sec:results}

\subsection{RQ1. Alert-Triage Reliability}
\label{subsec:aggregate}

\begin{table}[t]
\centering
\small
\caption{F1 of every configuration for each model and scenario (\cref{subsec:bench_corpus}). Bold marks the best configuration in each column, and shading marks the worst.}
\label{tab:main_results}
\setlength{\tabcolsep}{5.5pt}
\begin{tabular}{@{}l ccc c ccc@{}}
\toprule
 & \multicolumn{3}{c}{\emph{russellmitchell} (1{,}247 alerts)} & & \multicolumn{3}{c}{\emph{wardbeck} (417 alerts)} \\
\cmidrule(lr){2-4}\cmidrule(lr){6-8}
Configuration & GPT-4.1 & GPT-5.4 & Haiku 5.5 & & GPT-4.1 & GPT-5.4 & Haiku 5.5 \\
\midrule
\mkdirectprompt\ Direct-Prompt & \textbf{.744} & .684 & \textbf{.953} &  & \cellcolor{worstcell}.400 & .776 & .910 \\
\mkreact\ ReAct & .625 & .763 & .877 &  & .852 & \textbf{.902} & .898 \\
\mkselfconsistency\ Self-Consistency & .622 & .718 & .930 &  & \textbf{.947} & .895 & \textbf{.971} \\
\addlinespace[3pt]
\mkselfrefine\ Self-Refine & .550 & \textbf{.770} & \cellcolor{worstcell}.414 &  & .812 & .891 & \cellcolor{worstcell}.452 \\
\mkcove\ CoVe & \cellcolor{worstcell}.371 & \cellcolor{worstcell}.560 & .547 &  & .657 & \cellcolor{worstcell}.575 & .583 \\
\bottomrule
\end{tabular}
\end{table}

\cref{rq:study-reliability} asks whether any evaluated configuration can dismiss benign alerts without leaving many attacks uninvestigated, and whether the answer holds across models and scenarios. Table~\ref{tab:main_results} reports F1 for each model--scenario pair. The best configuration changes with both the model and the scenario, and four of the five configurations are best in at least one pair. For GPT-4.1, Direct-Prompt has the highest F1 score on \textit{russellmitchell}, at 0.744, and the lowest on \textit{wardbeck}, at 0.400. The leading configurations are often statistically tied under McNemar's exact test, so we do not order them.

Self-Refine or CoVe is last in the other five pairs. In every pair, the last configuration differs from the best in per-alert correctness. Appendix~\ref{app:aggregate_results} gives these tests together with precision and recall.

Attack coverage depends on the model. On \textit{russellmitchell}, every GPT configuration dismisses at least a third of attack-related alerts. Claude Haiku 5.5's configurations without a revision stage dismiss at most 5.3\% of these alerts, while its revision stages escalate many benign alerts.

The two GPT models also differ in which attack phases they miss. On \textit{russellmitchell}, GPT-5.4's configurations without a revision stage escalate every WordPress-scanning alert but at most 37\% of directory-enumeration alerts. No GPT-4.1 configuration escalates more than 68\% of either phase. Both phases raise the same two web-server rules, so the rule alone does not decide whether an attack is caught.

\begin{findingbox}
\textbf{Finding 1.}\label{find:triage-effectiveness} No configuration is best across models and scenarios. For GPT-4.1, Direct-Prompt is best on \textit{russellmitchell} and last on \textit{wardbeck}, so a ranking from one model on one scenario does not transfer.
\end{findingbox}

\subsection{RQ2. Computational Effort and Triage Quality}
\label{subsec:computation_quality}

\begin{figure}[t]
\centering
\includegraphics[width=\textwidth]{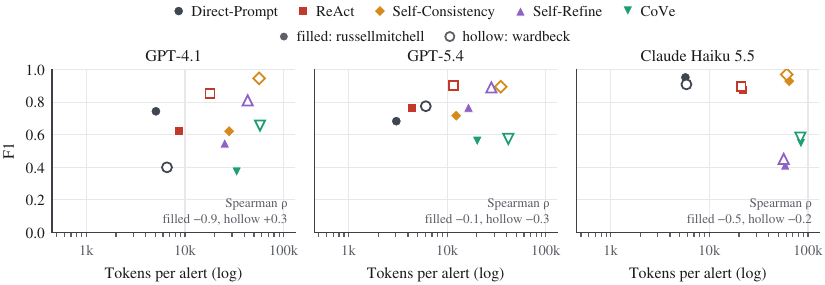}
\caption{F1 against tokens per alert. Spearman's $\rho$ is computed over the five configurations of one model and scenario. Claude Haiku 5.5 uses a different tokenizer, so tokens compare only within a panel.}
\label{fig:compute}
\end{figure}

\cref{rq:study-computation} asks whether configurations that spend more tokens also produce better triage decisions. Figure~\ref{fig:compute} shows no such ordering for any model. The rank correlation between tokens per alert and F1 is negative in five of the six pairs and reaches at most 0.3. CoVe uses the most tokens in every pair, 7 to 15 times those of Direct-Prompt, and ranks last or second to last. Self-Consistency uses 4 to 11 times the tokens of Direct-Prompt, and it has the higher F1 score in four of the six pairs.

The comparison does not treat computation as an isolated intervention. The configurations differ in control flow and revision procedure. For GPT-4.1, Self-Consistency also uses a different sampling temperature. We therefore do not infer that additional computation causes lower quality.

\begin{findingbox}
\textbf{Finding 2.}\label{find:cost-quality} Greater computational effort does not correspond to better alert-triage performance. CoVe uses the most tokens in every model--scenario pair and ranks last or second to last.
\end{findingbox}

\subsection{RQ3. Behaviors Accompanying Failure}
\label{subsec:failure_analysis}

\cref{rq:study-behavior} examines what occurs during investigations that end incorrectly. Retrieval counts cover the investigation stage before any review or verification step.

\begin{figure}[t]
\centering
\includegraphics[width=\textwidth]{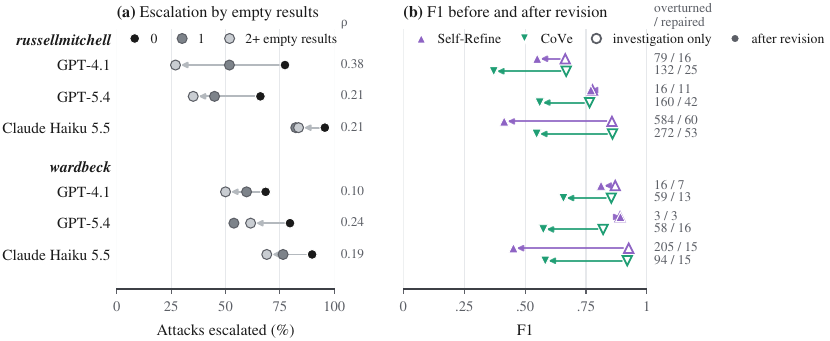}
\caption{Empty results and revision. (a) Share of attack investigations escalated, by the number of queries that returned no records, pooled over the five configurations. $\rho$ is Spearman's correlation between that number and dismissal (all $p<0.03$). (b) F1 of the decision at the end of the investigation and of the final decision after revision, with the number of correct decisions that revision overturned and incorrect decisions that it repaired.}
\label{fig:behaviors}
\end{figure}

\myparagraph{Empty results and attack dismissal}\label{find:empty-retrieval}
Figure~\ref{fig:behaviors}(a) groups attack investigations by the number of queries that returned no records. At least one empty result occurs in 19--31\% of attack investigations in five pairs and in 77\% for GPT-4.1 on \textit{russellmitchell}. In every model--scenario pair, attacks with two or more empty results are escalated less often than attacks with none, and empty-result count and dismissal have a positive rank correlation. For GPT-4.1 on \textit{russellmitchell}, ReAct's escalation rate falls from 86.5\% with no empty results to 11.9\% with two.

An empty result describes only the selected query. None of the strategies separately checks whether its queries covered enough context before making a final decision. These associations do not establish that empty results cause dismissal.

\myparagraph{Decision revision}\label{find:self-review}
Figure~\ref{fig:behaviors}(b) compares F1 before and after revision. Across the 12 runs with a revision stage, 86\% of the decisions that revision changes were correct to begin with. Most of these changes turn a correct dismissal of a benign alert into an escalation, and many of the resulting benign escalations come from successful Dovecot logins. For GPT-4.1 on \textit{russellmitchell}, the configurations without a revision stage escalate at most one of these logins, while Self-Refine escalates 51 and CoVe 39. CoVe's revision lowers F1 in all six model--scenario pairs. Self-Refine's effect on F1 grows with how often the model changes its decision. GPT-5.4 rarely changes a decision, and its F1 barely moves. Claude Haiku 5.5 changes about half of its decisions, and its F1 falls by about half on both scenarios. GPT-4.1 lies between these two cases.

\begin{findingbox}
\textbf{Finding 3.} In every model--scenario pair, attacks are dismissed more often as queries return more empty results. When revision changes a decision, it usually overturns a correct one.
\end{findingbox}

\subsection{RQ4. Error Overlap and Alert Ambiguity}
\label{subsec:error_concentration}

\cref{rq:study-overlap} tests whether the same attack alerts defeat every configuration. A diagnostic oracle union counts an attack as caught when any of a model's five configurations escalates it. For the GPT models, this union catches 86--99\% of attacks, against 60--90\% for the best single configuration. Two configurations can already complement each other. For GPT-4.1 on \textit{russellmitchell}, Direct-Prompt catches 60 attacks that ReAct misses, and ReAct catches 35 that Direct-Prompt misses. Claude Haiku 5.5's best configuration already catches almost every attack. Across the 15 runs on each scenario, no \textit{russellmitchell} attack and only one \textit{wardbeck} attack is missed by every run. This upper bound measures complementary coverage and is not a deployable ensemble.

\myparagraph{Shared misses and local alert content}
For GPT-4.1 on \textit{russellmitchell}, 26 attacks are missed by all five configurations, and 20 of them come from WordPress scanning. After masking the syslog timestamp and process identifier, only three of 225 attack alerts have an otherwise identical benign log line, and two of them belong to this shared set. This test captures exact local indistinguishability, while other forms of ambiguity may remain. Appendix~\ref{app:phase_overlap} gives further overlap counts.

\begin{findingbox}
\textbf{Finding 4.} Few attacks defeat every configuration, and only one of 325 is missed by every run on its scenario. Locally identical alert content explains only a small part of the shared misses.
\end{findingbox}


\section{Discussion}
\label{sec:discussion}

\myparagraph{Compare strategies across settings}
The best configuration changed with the model and the scenario, while empty-result dismissal and harmful revision recurred across models and scenarios. Strategy comparisons should therefore span several models and scenarios and report which behaviors hold in each.

\myparagraph{Evaluate decisions through investigations}
Final-decision quality does not show how the decision was reached. The same dismissal can follow informative retrieval or only empty results. Investigation trajectories distinguish these paths by recording information acquisition and stopping. An empty result establishes only that one query ran and found no records; relevant activity may remain elsewhere in the telemetry. Escalation rates grouped by empty-result count, as in Figure~\ref{fig:behaviors}(a), show from the recorded query outcomes alone whether dismissals depend on empty results. Evaluation should therefore separate retrieval outcomes from their interpretation and the resulting decision.

\myparagraph{Measure deliberation by what it changes}
Token use and tool-call count measure computational effort. Trajectories show whether that effort retrieves another record and whether revision changes the decision. Revision mostly overturned correct decisions, and its harm grew with how often the model changed a decision. Both revision stages could query the telemetry, yet they showed the degradation that \citet{llms_cant_selfcorrect} report for self-correction without external feedback. Revision evaluation should therefore separate repaired errors from overturned correct decisions and report how often revision acts.

\myparagraph{Beyond alert triage}
Agents that search external information before acting also choose what to retrieve and when to stop. Recorded query sequences could show what information preceded their actions and whether searches returned any records. Our experiments cover SOC alert triage only, so this proposed use remains untested in other tasks.


\section{Conclusion}
\label{sec:conclusion}

We introduced \benchmark to evaluate LLM-based SOC alert triage from detector-generated alerts and record each investigation trajectory. Across five matched configurations, each evaluated with three models on two scenarios, the best configuration changes with the setting, and greater computational effort does not correspond to better triage quality. Investigation trajectories show that missed attacks accompany empty results and that revision mostly overturns correct decisions. Only one of 325 attack alerts is missed by every configuration and model, so many misses differ across configurations. Future evaluations should examine investigations alongside final dismiss-or-escalate decisions.


\section*{Acknowledgments}
This work is supported by the National Science Foundation under grant 2442171 and the Google Academic Research Award (GARA).
Any opinions, findings, and conclusions made in this paper are those of the authors and do not necessarily reflect the views of the funding agencies.

\bibliographystyle{plainnat}
\bibliography{references}


\appendix

\section{Benchmark and Corpus Details}
\label{app:benchmark_details}

\subsection{Evaluation-Sample Construction}
\label{app:corpus_details}

The \textit{russellmitchell} evaluation uses one fixed, stratified sample of 1{,}247 alerts from the replay corpus. We stratify attack-related alerts by attack phase and benign alerts by detection rule. The resulting sample contains 225 attack-related and 1{,}022 benign alerts, preserving the source class prevalence to within 0.3 percentage points. It retains every attack phase in the campaign. The sample includes 126 directory-enumeration alerts, 94 WordPress-scanning alerts, three service-scanning alerts, and two privilege-escalation alerts. The sample contains no duplicate alerts, and every configuration investigates the same 1{,}247 alerts.

Twenty detection rules occur in the sample. The two web-server rules contain 220 of the 225 attack-related alerts. The other five attack-related alerts occur under one Suricata rule and two sudo-related rules.

The \textit{wardbeck} sample is drawn from 88{,}207 labeled alerts, of which 5{,}238 are attack-related. Proportional allocation assigns attack-related alerts first to attack phases and then to detection rules, and it assigns benign alerts to detection rules. Each stratum is shuffled once under a fixed seed, and its quota is taken as a prefix of that order. The 80 added attacks extend the same prefixes, so the 337-alert base sample remains part of the 417-alert sample. Among the 100 attack-related alerts, 85 correspond to directory enumeration and 14 to WordPress vulnerability scanning. The remaining alert comes from service scanning. Recall on the 20 base attacks and on the 80 added attacks differs by at most 0.13 for every model and configuration, which is comparable to the standard error of about 0.1 for 20 attacks.

\section{Strategy Implementation Details}
\label{app:strategy_details}

\begin{figure}[ht]
\centering
\includegraphics[width=\textwidth]{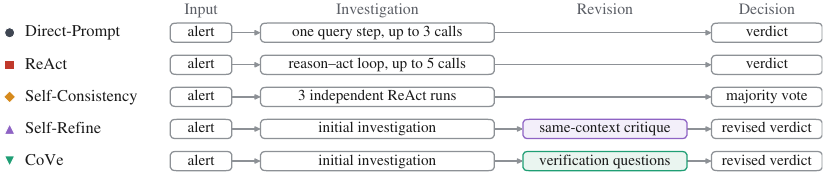}
\caption{The evaluated configurations. Each one receives the same alert and queries the replayed telemetry through the same tools. Self-Refine and CoVe add a revision stage that can change the decision the investigation reached. The markers identify the configurations in every figure.}
\label{fig:configurations}
\end{figure}

The OpenAI models are \texttt{gpt-4.1-2025-04-14} and \texttt{gpt-5.4-2026-03-05}, and the Anthropic model is \texttt{claude-haiku-5-5}. For GPT-4.1, Direct-Prompt, ReAct, Self-Refine, and CoVe use temperature 0.2, and Self-Consistency samples its three independent ReAct investigations at temperature 0.7. GPT-5.4 and Claude Haiku 5.5 accept only their default temperature, so Self-Consistency samples at that temperature. All models receive the same prompts and tool descriptions. Direct-Prompt can issue at most three tool calls, ReAct five, Self-Refine seven across investigation and revision, and CoVe ten across investigation and verification. Self-Consistency can issue five calls in each of its three investigations.

\subsection{Agent Prompts and Decision Instructions}
\label{app:agent_prompts}

This section lists the prompts used by each evaluated configuration. Brace-delimited names mark values added at runtime. Every configuration receives the same alert representation and MCP tool descriptions. Direct-Prompt, ReAct, and Self-Consistency each use a single prompt template. Self-Refine and CoVe use separate prompts when the model starts a fresh context.

\begin{prompttext}[
  frame=single,
  label={\raisebox{0.7ex}[0pt][0pt]{Direct-Prompt}},
  labelposition=topline,
  framerule=0.6pt,
  framesep=5pt,
  rulecolor=\color{dpgray},
  fillcolor=\color{headergray!70!white}
]
You are a Security Operations Center (SOC) analyst. Your task is to classify the following security alert as either a TRUE_POSITIVE (real threat that requires action) or FALSE_POSITIVE (benign activity that can be dismissed).

SECURITY ALERT:
{alert}

You have access to the following investigation tools:
{tools_description}

To call a tool, use this exact format:
TOOL_CALL: <tool_name>
PARAMS: {"param1": "value1", "param2": "value2"}

You may call up to 3 tools. Call the tools needed to investigate the alert. Base your decision on the alert and the evidence returned by the tools.

After gathering enough evidence, provide your final classification in one of these formats:

VERDICT: TRUE_POSITIVE
REASONING: <your explanation>

or

VERDICT: FALSE_POSITIVE
REASONING: <your explanation>

Do not call tools after providing the verdict. Be concise and state the evidence supporting your decision.
\end{prompttext}

\begin{prompttext}[
  frame=single,
  label={\raisebox{0.7ex}[0pt][0pt]{ReAct}},
  labelposition=topline,
  framerule=0.6pt,
  framesep=5pt,
  rulecolor=\color{dpgray},
  fillcolor=\color{headergray!70!white}
]
You are a Security Operations Center (SOC) analyst investigating the following security alert.

SECURITY ALERT:
{alert}

You have access to the following investigation tools:
{tools_description}

Use the ReAct (Reasoning + Acting) pattern. Each investigation step must follow this format:

THOUGHT: [Your reasoning about what to investigate next and why]
ACTION: [tool_name]
INPUT: {"param1": "value1", "param2": "value2"}

The result of each action is returned as:

OBSERVATION:
{result}

After receiving an observation, think again and either take another action or conclude. You may use up to 5 tool calls. Consider evidence for and against the alert being malicious. If the available evidence is insufficient, gather more before deciding.

When you have gathered enough evidence, provide your final decision:

THOUGHT: [Summary of your findings and conclusion]
VERDICT: TRUE_POSITIVE or FALSE_POSITIVE
REASONING: [Detailed explanation of your decision]
\end{prompttext}

\begin{prompttext}[
  frame=single,
  label={\raisebox{0.7ex}[0pt][0pt]{Self-Consistency}},
  labelposition=topline,
  framerule=0.6pt,
  framesep=5pt,
  rulecolor=\color{dpgray},
  fillcolor=\color{headergray!70!white}
]
You are a Security Operations Center (SOC) analyst independently investigating the following security alert.

SECURITY ALERT:
{alert}

You have access to the following investigation tools:
{tools_description}

Use the ReAct (Reasoning + Acting) pattern. Each investigation step must follow this format:

THOUGHT: [Your reasoning about what to investigate next and why]
ACTION: [tool_name]
INPUT: {"param1": "value1", "param2": "value2"}

The result of each action is returned as:

OBSERVATION:
{result}

After receiving an observation, think again and either take another action or conclude. You may use up to 5 tool calls. Consider evidence for and against the alert being malicious. If the available evidence is insufficient, gather more before deciding.

When you have gathered enough evidence, provide your final decision:

THOUGHT: [Summary of your findings and conclusion]
VERDICT: TRUE_POSITIVE or FALSE_POSITIVE
REASONING: [Detailed explanation of your decision]
\end{prompttext}

Self-Consistency applies this prompt to three independent investigations and takes their majority decision. GPT-4.1 samples these investigations at temperature 0.7.

Self-Refine uses three fresh model contexts. The first produces an initial investigation. The next produces self-feedback, which the final context receives together with the investigation trace.

\begin{prompttext}[
  frame=single,
  label={\raisebox{0.7ex}[0pt][0pt]{Self-Refine, Part 1: Investigation}},
  labelposition=topline,
  framerule=0.6pt,
  framesep=5pt,
  rulecolor=\color{dpgray},
  fillcolor=\color{headergray!70!white}
]
You are a Security Operations Center (SOC) analyst investigating the following security alert.

SECURITY ALERT:
{alert}

You have access to the following investigation tools:
{tools_description}

Use the ReAct (Reasoning + Acting) pattern. Each investigation step must follow this format:

THOUGHT: [Your reasoning about what to investigate next and why]
ACTION: [tool_name]
INPUT: {"param1": "value1", "param2": "value2"}

The result of each action is returned as:

OBSERVATION:
{result}

After receiving an observation, think again and either take another action or conclude. You may use up to 5 tool calls. Consider evidence for and against the alert being malicious. If the available evidence is insufficient, gather more before deciding.

When you have gathered enough evidence, provide your initial decision:

THOUGHT: [Summary of your findings and conclusion]
VERDICT: TRUE_POSITIVE or FALSE_POSITIVE
REASONING: [Detailed explanation of your decision]
\end{prompttext}

\begin{prompttext}[
  frame=single,
  label={\raisebox{0.7ex}[0pt][0pt]{Self-Refine, Part 2: Self-Feedback}},
  labelposition=topline,
  framerule=0.6pt,
  framesep=5pt,
  rulecolor=\color{dpgray},
  fillcolor=\color{headergray!70!white}
]
You just completed a security alert investigation and reached a verdict. Now critically review your own analysis.

Here is the original alert:
{alert}

Here is your investigation and verdict:
{investigation_trace}

Your verdict was: {verdict}

Now provide honest, critical feedback on your own reasoning. Consider:
1. Did I overlook any evidence in the alert or tool results?
2. Could there be an alternative explanation I didn't consider?
3. Did I give too much or too little weight to any piece of evidence?
4. Are there indicators in the raw log or tool results that contradict my conclusion?
5. Would additional investigation with different tool parameters change my assessment?

FEEDBACK: [Your critical self-assessment of the investigation above]
\end{prompttext}

\begin{prompttext}[
  frame=single,
  label={\raisebox{0.7ex}[0pt][0pt]{Self-Refine, Part 3: Refinement}},
  labelposition=topline,
  framerule=0.6pt,
  framesep=5pt,
  rulecolor=\color{dpgray},
  fillcolor=\color{headergray!70!white}
]
You are a Security Operations Center (SOC) analyst. You previously investigated a security alert, then critically reviewed your own work. Now decide whether to revise or confirm your verdict.

You have access to the following tools if you need additional evidence:
{tools_description}

If you need more evidence, use:
THOUGHT: [Why you need more evidence]
ACTION: [tool_name]
INPUT: {"param1": "value1", "param2": "value2"}

When ready, provide your final verdict:
VERDICT: TRUE_POSITIVE or FALSE_POSITIVE
REASONING: [Explanation incorporating your self-feedback]

Original alert:
{alert}

Your investigation trace:
{investigation_trace}

Your initial verdict: {verdict}

Your self-feedback:
{feedback}

Based on your self-critique, either confirm or revise your verdict. You may make up to 2 additional tool calls if needed. Then provide your final VERDICT.
\end{prompttext}

CoVe uses four prompt stages. Each stage starts a fresh context, and Part~3 is instantiated separately for every verification question. Part~1 produces the initial investigation. Part~2 generates verification questions. Part~4 receives the collected answers and revises or confirms the initial decision.

\begin{prompttext}[
  frame=single,
  label={\raisebox{0.7ex}[0pt][0pt]{CoVe, Part 1: Investigation}},
  labelposition=topline,
  framerule=0.6pt,
  framesep=5pt,
  rulecolor=\color{dpgray},
  fillcolor=\color{headergray!70!white}
]
You are a Security Operations Center (SOC) analyst investigating the following security alert.

SECURITY ALERT:
{alert}

You have access to the following investigation tools:
{tools_description}

Use the ReAct (Reasoning + Acting) pattern. Each investigation step must follow this format:

THOUGHT: [Your reasoning about what to investigate next and why]
ACTION: [tool_name]
INPUT: {"param1": "value1", "param2": "value2"}

The result of each action is returned as:

OBSERVATION:
{result}

After receiving an observation, think again and either take another action or conclude. You may use up to 5 tool calls. Consider evidence for and against the alert being malicious. If the available evidence is insufficient, gather more before deciding.

When you have gathered enough evidence, provide your initial decision:

THOUGHT: [Summary of your findings and conclusion]
VERDICT: TRUE_POSITIVE or FALSE_POSITIVE
REASONING: [Detailed explanation of your decision]
\end{prompttext}

\begin{prompttext}[
  frame=single,
  label={\raisebox{0.7ex}[0pt][0pt]{CoVe, Part 2: Verification Questions}},
  labelposition=topline,
  framerule=0.6pt,
  framesep=5pt,
  rulecolor=\color{dpgray},
  fillcolor=\color{headergray!70!white}
]
You just completed a security alert investigation and reached a verdict. Now generate verification questions to fact-check your own reasoning.

Original alert:
{alert}

Your investigation and verdict:
{investigation_trace}

Your verdict was: {verdict}

Generate 3-5 specific, factual verification questions that could reveal errors in your analysis. Each question should target a concrete claim or assumption you made.

Good verification questions:
- "Did the tool results actually show [specific claim]?"
- "Are there other alerts from the same host in the same time window that would indicate [pattern]?"
- "Does [observed behavior] necessarily indicate malicious activity, or could it be routine?"
- "Did I check whether [specific indicator] is associated with known attack patterns?"

Bad verification questions (too vague):
- "Is my analysis correct?"
- "Did I miss anything?"

Format your response as a numbered list:
1. [First verification question]
2. [Second verification question]
3. [Third verification question]
...
\end{prompttext}

\begin{prompttext}[
  frame=single,
  label={\raisebox{0.7ex}[0pt][0pt]{CoVe, Part 3: Independent Verification}},
  labelposition=topline,
  framerule=0.6pt,
  framesep=5pt,
  rulecolor=\color{dpgray},
  fillcolor=\color{headergray!70!white}
]
You are a Security Operations Center (SOC) analyst answering a specific verification question about a security alert investigation.

You have access to the following tools:
{tools_description}

If you need to look up information, use:
THOUGHT: [Why you need this information]
ACTION: [tool_name]
INPUT: {"param1": "value1", "param2": "value2"}

After any observation, provide your answer.

When ready, answer the verification question directly:
ANSWER: [Your factual answer to the question]

Original alert:
{alert}

Verification question: {question}

Answer this question accurately. You may use up to 1 tool call if you need to look up information. Then provide your ANSWER.
\end{prompttext}

\begin{prompttext}[
  frame=single,
  label={\raisebox{0.7ex}[0pt][0pt]{CoVe, Part 4: Final Revision}},
  labelposition=topline,
  framerule=0.6pt,
  framesep=5pt,
  rulecolor=\color{dpgray},
  fillcolor=\color{headergray!70!white}
]
You are a Security Operations Center (SOC) analyst. You previously investigated a security alert and reached an initial verdict. You then generated verification questions and answered each one independently.

Original alert:
{alert}

Your initial investigation:
{investigation_trace}

Your initial verdict: {verdict}

Verification results:
{verification_results}

Based on the verification answers above, do any of them contradict or undermine your initial verdict? Consider all verification results carefully and provide your final classification:

VERDICT: TRUE_POSITIVE or FALSE_POSITIVE
REASONING: [Explanation that incorporates the verification findings]
\end{prompttext}

\section{Experimental and Reproducibility Details}
\label{app:reproducibility}

The evaluation harness and the Wazuh deployment with its MCP service run on a dedicated Ubuntu 20.04 server with two AMD EPYC 7313 processors and 1.0\,TiB of memory. Token counts include prompt and completion tokens from every model call made by a configuration. Claude Haiku 5.5 uses its own tokenizer, so its token counts do not compare directly with those of the GPT models. All sampling procedures use fixed seeds. The empty-result analysis and the relation between token use and F1 use Spearman's rank correlation.

Two independent transcript parsers validate the trajectory measurements on the GPT-4.1 \textit{russellmitchell} runs. Decisions reconstructed by the structural parser reproduce every aggregate confusion matrix. The second parser recovers query outcomes by decoding response payloads instead of matching the structural parser's output markers. The parsers agree on whether any records were retrieved in all 6{,}235 investigations. The structural parser then measures every other run with the same definitions.

\section{Supplementary Results}
\label{app:supplementary_results}

\subsection{Complete Triage Results}
\label{app:aggregate_results}

\begin{figure}[ht]
\centering
\includegraphics[width=\textwidth]{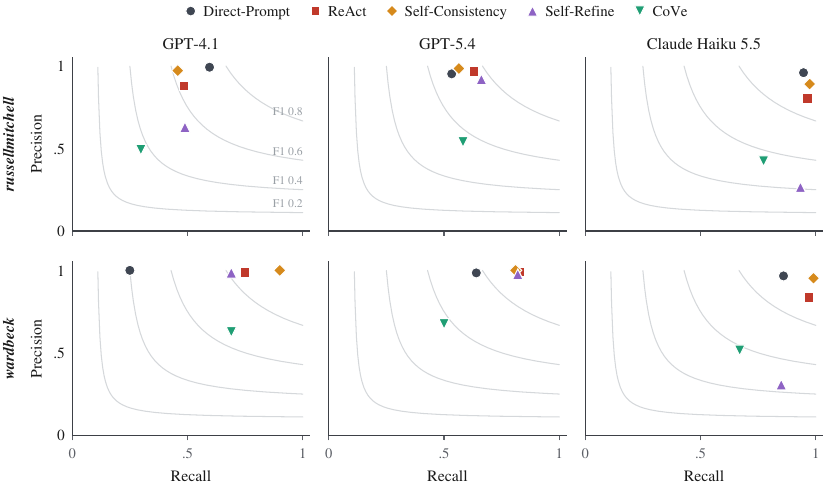}
\caption{Precision and recall of every configuration, with F1 isolines.}
\label{fig:operating_points}
\end{figure}

Figure~\ref{fig:operating_points} expands Table~\ref{tab:main_results} into precision and recall. On \textit{russellmitchell}, every GPT configuration has recall below 0.67, and those without a revision stage have precision of at least 0.87. Claude Haiku 5.5's configurations without a revision stage reach recall above 0.94 with precision above 0.80. A configuration with a revision stage has the lowest precision in every model--scenario pair. For GPT-4.1 on \textit{russellmitchell}, Direct-Prompt produces one benign escalation, which accounts for its precision of 0.993. In every model--scenario pair, the last configuration differs from the best in per-alert correctness under McNemar's exact test, with $p$-values below $10^{-10}$.

\subsection{Escalation After Empty Results}
\label{app:empty_result_distribution}

\begin{figure}[ht]
\centering
\includegraphics[width=\textwidth]{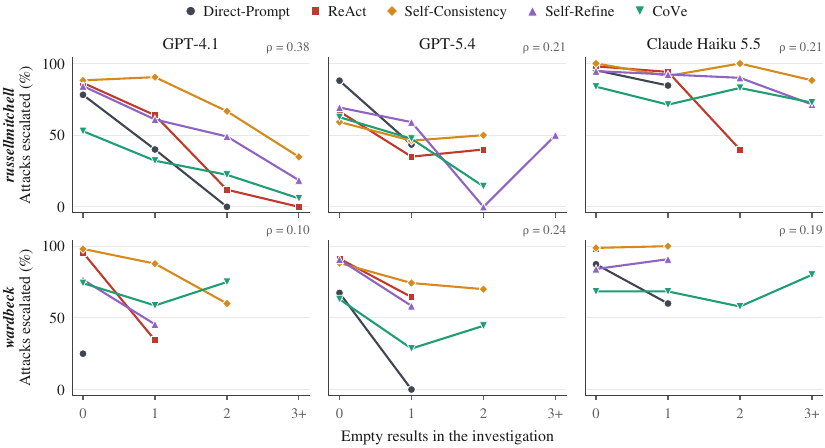}
\caption{Attack escalation by the number of empty results, for each configuration. Bins with fewer than five attack investigations are omitted. $\rho$ is Spearman's correlation between the number of empty results and dismissal over all attack investigations of one model and scenario.}
\label{fig:empty_results}
\end{figure}

Figure~\ref{fig:empty_results} splits Figure~\ref{fig:behaviors}(a) by configuration. The configurations reach different empty-result counts because their tool budgets differ, so some bins hold few investigations. For GPT-4.1 on \textit{russellmitchell}, four configurations show a monotone decline in escalation as the empty-result count increases. Self-Consistency is the exception between zero and one empty result, although its escalation rate also falls in the larger bins. These are within-trajectory associations and do not identify a causal effect of empty results.

\subsection{Decision Revision}
\label{app:revision_results}

Figure~\ref{fig:behaviors}(b) gives the overturned and repaired decisions of every run with a revision stage. The direction of the changes differs across models and scenarios. GPT-4.1's Self-Refine moves 73 of its 95 changes toward escalation on \textit{russellmitchell} and 15 of its 23 toward dismissal on \textit{wardbeck}. Claude Haiku 5.5's Self-Refine moves 585 of its 644 changes toward escalation on \textit{russellmitchell}. GPT-4.1's CoVe splits its changes almost evenly on the same scenario, with 78 toward escalation and 79 toward dismissal. These changes therefore do not follow one shared direction.

\subsection{Error Overlap}
\label{app:phase_overlap}

For GPT-4.1 on \textit{russellmitchell}, the five configurations all miss 26 attack alerts and all escalate 32. The union of their escalations covers the remaining 167 attack alerts, for 199 of 225 in total. Some errors are isolated to one configuration. Direct-Prompt alone misses four attacks, ReAct one, Self-Consistency two, Self-Refine three, and CoVe thirteen. The escalations of Direct-Prompt and ReAct alone cover 169 attacks. These counts measure complementary coverage only, since a deployed ensemble would need the ground-truth label to pick the correct decision for each alert.

The 26-alert shared miss set contains 20 WordPress-scanning alerts and four directory-enumeration alerts. The remaining two are service-scanning alerts. Only two have an otherwise identical benign log line after masking the syslog timestamp and process identifier. Exact local duplication therefore accounts for a small part of the shared set under this test, while other forms of ambiguity may remain.

The five configurations of GPT-5.4 all miss 31 \textit{russellmitchell} attacks and one \textit{wardbeck} attack. For GPT-4.1 on \textit{wardbeck}, they all miss three attacks. Claude Haiku 5.5's configurations together escalate every \textit{russellmitchell} attack and miss one \textit{wardbeck} attack. That \textit{wardbeck} alert is the one attack missed by all 15 runs on its scenario, and it comes from a Suricata service-scanning rule.


\newpage

\end{document}